\documentclass[aps,prd,reprint,superscriptaddress,nofootinbib,floatfix]{revtex4-2}
\usepackage{graphicx}
\usepackage{amsmath,amssymb}
\usepackage{booktabs}
\newcommand{\RR}{\raggedright\let\\\tabularnewline}
\usepackage{xcolor}
\usepackage[colorlinks=true,linkcolor=blue,urlcolor=blue,citecolor=blue]{hyperref}

\begin{document}

\title{Neural-network holographic QCD for $N_f=0$, $2$, and $2+1+1$ flavors:\\ Equation of state and critical endpoint}

\author{De-Xing Zhu}
\affiliation{Institute of Particle Physics and Key Laboratory of Quark and Lepton Physics (MOE), Central China Normal University, Wuhan 430079, China}

\author{De-Fu Hou}
\email{houdf@ccnu.edu.cn}
\affiliation{Institute of Particle Physics and Key Laboratory of Quark and Lepton Physics (MOE), Central China Normal University, Wuhan 430079, China}

\author{Long-Gang Pang}
\email{lgpang@ccnu.edu.cn}
\affiliation{Institute of Particle Physics and Key Laboratory of Quark and Lepton Physics (MOE), Central China Normal University, Wuhan 430079, China}

\begin{abstract}
Direct lattice QCD simulations cannot access the region of the phase diagram where a critical endpoint (CEP) may exist.
We use a neural-network holographic framework to reconstruct the warp factor $A(z)$ of a five-dimensional Einstein--Maxwell--dilaton (EMD) model from lattice thermodynamics for $N_f=0$, $2$, and $2+1+1$ flavors. For dynamical quarks we also reconstruct the gauge kinetic function $f(z)$.
The entropy density constrains the geometry in all three systems. For dynamical quarks, the second-order baryon susceptibility $\chi_2^B$ and a Taylor estimate of the baryon density at $\mu_B/T=1$ constrain the gauge sector beyond leading order in $\mu_B$.
The reconstructed zero-density equations of state agree with lattice results over the respective calibration intervals. For $2+1+1$ flavors, the crossover curvature $\kappa_2\simeq0.013$ agrees with lattice QCD, although the crossover line was not used in the fit.
The black-hole branches merge near $(T,\mu_B)=(174,538)$~MeV for the two-flavor fit with heavy pions and near $(100,893)$~MeV for the physical-mass $(2+1+1)$-flavor fit. We use these mergers to estimate the CEP. The physical-mass estimate lies outside the region $\mu_B<450$~MeV excluded at $2\sigma$ for strangeness-neutral QCD. The slopes of the fixed-$\mu_B$ equal-area lines differ from the Clausius--Clapeyron values by $31\%$--$62\%$, limiting their interpretation as equilibrium coexistence boundaries.
With a $5\%$ tolerance in the low-temperature hadron-resonance-gas (HRG) matching protocol, the central $(2+1+1)$-flavor endpoint estimate shifts to approximately $(95,962)$~MeV, with little change in the low-density crossover temperature or curvature.
\end{abstract}

\maketitle


\section{Introduction}
Mapping the phase structure of strongly interacting matter at finite temperature $T$ and baryon chemical potential $\mu_B$ is a central goal of quantum chromodynamics (QCD)~\cite{Ratti:2018ksb,Aarts:2023vsf}.
Relativistic heavy-ion collisions at RHIC and the LHC probe the quark--gluon plasma through bulk, heavy-flavor, and jet observables~\cite{Muller:2012zq,ALICE:2012wz,CMS:2016itk,Wang:2019vhg,Wang:2022fwq,Li:2024uzk,Xie:2024xbn}. The RHIC Beam Energy Scan explores baryon-rich matter~\cite{Jin:2018lbk,Chen:2024aom} in search of a critical endpoint (CEP), for which nonmonotonic net-proton fluctuations are a possible signal~\cite{STAR:2020tga,Luo:2017faz}.
At $\mu_B=0$, lattice QCD with physical quark masses establishes a smooth crossover~\cite{Aoki:2006we,HotQCD:2019xnw,Borsanyi:2010bp,HotQCD:2018pds} and determines the equation of state (EoS) and conserved-charge fluctuations with high precision~\cite{Borsanyi:2013bia,HotQCD:2014kol,Borsanyi:2011sw,Ding:2015ona,Bazavov:2017dus,Borsanyi:2018grb}.
At real $\mu_B\neq0$, the sign problem~\cite{deForcrand:2009zkb,Aarts:2015tyj} restricts reweighting~\cite{Fodor:2001au}, Taylor expansions~\cite{Allton:2003vx,Borsanyi:2012cr,Bollweg:2022rps}, and imaginary-$\mu_B$ continuations~\cite{deForcrand:2002hgr,DElia:2002tig,Bellwied:2015rza,Borsanyi:2020fev} to $\mu_B/T\lesssim2$--$3$~\cite{HotQCD:2018pds,Borsanyi:2020fev,Bollweg:2022rps}. For strangeness-neutral matter, lattice analyses exclude a CEP at $\mu_B<450$~MeV at the $2\sigma$ level~\cite{Giordano:2020huj,Borsanyi:2025dyp}. Functional QCD calculations place the CEP at $\mu_B\approx600$--$650$~MeV~\cite{Fu:2019hdw,Fu:2022gou,Gao:2020qsj,Gunkel:2021oya}.
The thermodynamics also depends on flavor content. Pure SU(3) Yang--Mills theory ($N_f=0$) undergoes a first-order deconfinement transition~\cite{Borsanyi:2012ve}, whereas dynamical quarks increase the number of degrees of freedom and soften the transition. Lattice data are available for $N_f=2$~\cite{Allton:2003vx,Burger:2014xga,Datta:2016ukp} and $N_f=2+1+1$ (including dynamical charm)~\cite{Borsanyi:2016ksw,Borsanyi:2018grb,Borsanyi:2025dyp}.
These data sets enable effective descriptions calibrated at $\mu_B=0$ to examine how flavor content shapes the continuation to finite density.

Holographic QCD provides a nonperturbative framework in which equilibrium thermodynamics is encoded in five-dimensional black-hole backgrounds~\cite{Rougemont:2023gfz,ZHU:2024gxy}, including improved holographic QCD~\cite{Gursoy:2007er,Gursoy:2008bu} and Veneziano-limit constructions extending to cold dense matter and neutron stars~\cite{Jarvinen:2011qe,Alho:2012mh,Alho:2013hsa,Ishii:2019gta,Jokela:2018ers}.
In Einstein--Maxwell--dilaton (EMD) models~\cite{Gubser:2008ny,DeWolfe:2010he}, the warp factor encodes conformal symmetry breaking and the Maxwell coupling governs the baryon-density response.
EMD calibrations to lattice thermodynamics include Bayesian analyses~\cite{Hippert:2023bel,Zhu:2025gxo,Zhu:2026vve} and semianalytic potential reconstructions~\cite{He:2013qq,Yang:2014bqa,Yang:2015aia}. EMD models have been used to locate the crossover, first-order transition, and CEP and to study critical exponents and chiral--deconfinement separation~\cite{Critelli:2017oub,Rougemont:2017tlu,Knaute:2017opk,Grefa:2021qvt,Zeng:2025tcz,Chen:2019rez,Chen:2018vty,Sun:2025uga}. They have also been used to study the effects of rotation and magnetic fields~\cite{Chen:2020ath,Zhao:2022uxc,Chen:2024jet,Fang:2021ucy,Chen:2021gop}.
Calibrations to two-flavor~\cite{Zhao:2023gur}, $(2+1)$-flavor~\cite{Shen:2025zkj,Zhu:2025gxo,Zhu:2026vve}, and $(2+1+1)$-flavor lattice data yield different CEP estimates~\cite{Chen:2024mmd,Jokela:2026jkh}.
Such backgrounds have been used to study heavy-flavor observables~\cite{Zhu:2025xiz,Guo:2024qiq,Zhang:2024dve,Chen:2017lsf,Jiang:2022zbt,Yu:2023hzl,Jiang:2023lmj,Chen:2021bkc}, transport~\cite{Chen:2025fpd,Chen:2024epd,Zhang:2025wxi}, the Schwinger effect~\cite{Lin:2024mct}, holographic complexity~\cite{Chang:2025btj}, and vector-meson properties~\cite{Chen:2026dlv}.
Reconstructing the bulk functions from boundary thermodynamic data is an inverse problem.

Machine learning offers a flexible route to this inverse problem in high-energy nuclear physics~\cite{He:2023zin,Chen:2026mtw}, enabling direct neural-network reconstructions of bulk geometries across heavy-quark, pure-gauge, mesonic, and magnetic systems~\cite{Hashimoto:2018ftp,Hashimoto:2018bnb,Akutagawa:2020yeo,Gan:2017nyt,Luo:2024iwf,Mansouri:2024uwc,Dai:2025dir,Zhang:2026zoz,Chen:2025kqb,Jiang:2026kpf,Cai:2024eqa,Liu:2026rmo}.
Machine learning has been used to calibrate fixed or refined analytic EMD parametrizations~\cite{Chen:2024ckb,Chen:2024mmd,Li:2025lmp,Chen:2025goz,Chen:2026cio}. In our previous neural-network holographic model (NNHM)~\cite{Zhu:2026dmc}, we represented $A(z)$ and $f(z)$ directly with neural networks constrained by $(2+1)$-flavor lattice and hadron-resonance-gas (HRG) inputs. This reduced the dependence on a prescribed analytic form.

We extend the reconstruction to $N_f=0$, $2$, and $2+1+1$ and compare the resulting equations of state. For the two dynamical-flavor systems, we examine the finite-density phase structure and test how low-temperature HRG input affects the $(2+1+1)$-flavor endpoint estimate.

Section~\ref{sec:emd} introduces the EMD framework, and Sec.~\ref{sec:training} describes the inputs and reconstruction. We present the learned backgrounds, equations of state, and finite-density phase structure in Sec.~\ref{sec:results} and our conclusions in Sec.~\ref{sec:conclusions}.


\section{EMD framework and thermodynamics}\label{sec:emd}
\subsection{Bulk background}
We consider the five-dimensional EMD action in the Einstein frame,
\begin{equation}
 \begin{split}
 S={}&\frac{1}{16\pi G_5}\int\mathrm{d}^5x\sqrt{-g}\,
 \bigg[R-\frac{1}{2}(\partial\phi)^2\\
 &\hspace{3.2em}-V(\phi)-\frac{f(\phi)}{4}F_{MN}F^{MN}\bigg],
 \end{split}
 \label{eq:action}
\end{equation}
where $G_5$ is the five-dimensional Newton constant, $g=\det g_{MN}$, and $R$ is the Ricci scalar of the bulk metric $g_{MN}$. The potential $V(\phi)$ and the gauge kinetic function $f(\phi)$ depend on the dilaton $\phi$. The bulk U(1) field $\mathcal{A}_M$ is dual to the baryon current and has field strength $F_{MN}=\partial_M\mathcal{A}_N-\partial_N\mathcal{A}_M$, with $M,N$ running over the five bulk coordinates.
For homogeneous and isotropic states we take the metric ansatz
\begin{equation}
 \mathrm{d} s^2=\frac{e^{2A(z)}}{z^2}
 \left[-g(z)\mathrm{d} t^2+\frac{\mathrm{d} z^2}{g(z)}+\mathrm{d}\vec{x}^{\,2}\right]
 \label{eq:metric}
\end{equation}
with warp factor $A(z)$ and blackening function $g(z)$. The radial coordinate $z$ runs from the AdS boundary at $z=0$ to the horizon at $z=z_h$, where $g(z_h)=0$. We set the AdS radius $L=1$, use $G\equiv G_5/L^3$ (with $L^2$ similarly factored out of the dimensionless gauge kinetic function $f$), and measure $z$ in $\mathrm{GeV}^{-1}$.
At the boundary, $A(0)=\phi(0)=0$ and $g(0)=1$. The only nonzero component of the gauge field is $\mathcal{A}_t=\Phi(z)$. In the regular gauge $\Phi(z_h)=0$, its boundary value $\Phi(0)=\mu_B$ is the baryon chemical potential.

Following the potential-reconstruction approach~\cite{He:2013qq,Yang:2014bqa,Chen:2024ckb,Chen:2024mmd}, we specify $A(z)$ and $f(z)\equiv f[\phi(z)]$ through the learned profiles and solve the remaining field equations at each horizon position and chemical potential.
The Einstein equations then fix the dilaton potential $V(\phi)$. We can evaluate the thermodynamic quantities below without specifying it explicitly. With $A(z)$ and $f(z)$ held fixed across states $(z_h,\mu_B)$, the reconstructed $V(\phi)$ depends implicitly on the state. We treat these backgrounds as an effective description and evaluate grand-potential differences along fixed-$\mu_B$ trajectories in Sec.~\ref{sec:cep}.
The Einstein equations relate the dilaton profile to the warp factor,
\begin{equation}
 \phi^{\prime\,2}(z)=6\left[A'^2(z)-A''(z)-\frac{2A'(z)}{z}\right].
 \label{eq:reality}
\end{equation}
Primes denote derivatives with respect to $z$. For this ansatz, the null energy condition requires $\phi^{\prime\,2}(z)\geq0$ throughout $0<z\leq z_h$. Our gauge parametrization enforces $f(z)>0$ throughout the same interval.

It is convenient to define the radial integrals
\begin{align}
 I_1(z)&=\int_0^z\mathrm{d} u\,u^3e^{-3A(u)},\nonumber\\
 I_2(z)&=\int_0^z\mathrm{d} u\,\frac{u\, e^{-A(u)}}{f(u)},\label{eq:integrals}\\
 I_3(z)&=\int_0^z\mathrm{d} u\,u^3e^{-3A(u)}I_2(u).\nonumber
\end{align}
We denote their horizon values by $I_k\equiv I_k(z_h)$.
We write the Einstein equations as $R_{MN}-\frac{1}{2}g_{MN}R=T_{MN}$, so the Maxwell term from Eq.~\eqref{eq:action} enters $T_{MN}$ with prefactor $f/2$. With the boundary conditions above, the Maxwell and Einstein equations give
\begin{align}
 \Phi(z)&=\mu_B\left[1-\frac{I_2(z)}{I_2}\right],\label{eq:phi}\\
 g(z)&=1-\frac{I_1(z)}{I_1}
 +\frac{\mu_B^2}{I_2^2}\left[I_3(z)-\frac{I_3}{I_1}I_1(z)\right].
 \label{eq:blackening}
\end{align}
We retain $f(0)$ as a free normalization of the gauge sector. Together with $G$, it sets the overall scale of the baryon response.

\subsection{Thermodynamic observables}
The Hawking temperature $T=|g'(z_h)|/(4\pi)$ takes the form
\begin{align}
 T(z_h,\mu_B)&=T_0(z_h)\left[1-\mu_B^2 C(z_h)\right],\label{eq:temperature}\\
 T_0(z_h)&=\frac{z_h^3e^{-3A(z_h)}}{4\pi I_1},
 \qquad C(z_h)=\frac{I_1I_2-I_3}{I_2^2},
 \label{eq:tcfunctions}
\end{align}
where $T_0$ is the temperature at $\mu_B=0$ and $C>0$ is the coefficient of the relative temperature shift at fixed $z_h$, with physical black-hole horizons requiring $1-\mu_B^2C(z_h)\geq0$ (i.e., $T\geq0$).
The entropy density $s$ follows from the horizon area and the net baryon density $n_B$ from the radially conserved electric flux,
\begin{equation}
 s=\frac{e^{3A(z_h)}}{4Gz_h^3},
 \qquad n_B=\frac{\mu_B}{16\pi G I_2}.
 \label{eq:densities}
\end{equation}
At zero chemical potential, the second-order baryon susceptibility is
\begin{equation}
 \chi_2^B(T)=\left.\frac{1}{T^2}\frac{\partial n_B}{\partial\mu_B}\right|_{T,\,\mu_B=0}
 =\frac{1}{16\pi G I_2 T^2},
 \label{eq:chi2}
\end{equation}
with $T=T_0(z_h)$. At nonzero chemical potential, derivatives at fixed $T$ also include the implicit dependence of $z_h$ on $\mu_B$.

The entropy constrains the warp factor and the normalization $G$ along the $\mu_B=0$ branch. Once this sector is calibrated, the susceptibility constrains $I_2$, a weighted radial integral of $1/f(z)$.
Together, $A(z)$ and $f(z)$ determine $C(z_h)$ and hence the finite-density deformation of the temperature, so that the finite-density phase structure depends on both sectors.

At $\mu_B=0$, the pressure $p$ is obtained from
\begin{equation}
 p(T)=p(T_{\rm ref})+\int_{T_{\rm ref}}^T s(T')\,\mathrm{d} T'.
 \label{eq:pressure}
\end{equation}
The reference pressure $p(T_{\rm ref})$ for each fit is specified in Sec.~\ref{sec:eos}.
The energy density is $\epsilon=Ts-p$ and the trace anomaly is $\epsilon-3p$. Along the $\mu_B=0$ branch the squared speed of sound $c_s^2=\mathrm{d}p/\mathrm{d}\epsilon$ becomes
\begin{equation}
 c_s^2=\frac{s}{T\,\mathrm{d} s/\mathrm{d} T}
 =\frac{s/T^3}{3s/T^3+T\,\mathrm{d}(s/T^3)/\mathrm{d} T}.
 \label{eq:sound}
\end{equation}
Once the reference pressure is specified, these observables follow from the fitted entropy without additional fit parameters. Comparison with lattice results tests both the integrated entropy and its local slope along the zero-density branch.

\subsection{\texorpdfstring{Crossover, critical endpoint, and fixed-$\mu_B$ equal-area line}{Crossover, critical endpoint, and fixed-muB equal-area line}}\label{sec:cep}
At fixed $\mu_B$, Eq.~\eqref{eq:temperature} defines a family of black holes parametrized by $z_h$. For the dynamical-flavor backgrounds, $T(z_h)$ is monotonic in the crossover regime. Beyond the CEP it develops two turning points, with three black-hole solutions at each temperature between the extrema.
The window closes where the two turning points of $T(z_h)$ merge,
\begin{equation}
 \left(\frac{\partial T}{\partial z_h}\right)_{\mu_B}=0,
 \qquad
 \left(\frac{\partial^2T}{\partial z_h^2}\right)_{\mu_B}=0,
 \label{eq:cusp}
\end{equation}
which defines the horizon-branch merger (cusp) used as our CEP estimate. Since $s(z_h)$ is monotonic (as guaranteed by $\phi^{\prime\,2}\geq0$), the merger is a stationary inflection point of $T(s)$ at fixed $\mu_B$, where the heat capacity density $C_{\mu_B}=T(\partial s/\partial T)_{\mu_B}$ diverges.
Writing $T=T_0-\mu_B^2H$ with $H(z_h)\equiv T_0(z_h)C(z_h)$, Eq.~\eqref{eq:cusp} becomes, for $H'\neq0$,
\begin{equation}
 T_0''H'-T_0'H''=0,
 \qquad \mu_{B,*}^2=\frac{T_0'}{H'},
 \label{eq:cusp_reduced}
\end{equation}
where primes on $T_0$ and $H$ denote derivatives with respect to $z_h$. Each root $z_h^*$ of the first equation gives a candidate $\mu_{B,*}$ through the second. We require $\mu_{B,*}^2>0$, $T_*>0$, and $(\partial^3T/\partial z_h^3)_{\mu_{B,*}}<0$. Among the admissible roots, we take the smallest positive $\mu_{B,*}$ at which turning points appear. The corresponding critical temperature is $T_*=T_0(z_h^*)-\mu_{B,*}^2H(z_h^*)$.

For $\mu_B>\mu_{B,*}$, integrating $\mathrm{d}\Omega=-s\,\mathrm{d}T$ along the fixed-$\mu_B$ black-hole family defines
\begin{equation}
 \Omega(z_h;\mu_B)=\Omega(z_{\rm ref};\mu_B)-\int_{z_{\rm ref}}^{z_h}\mathrm{d} z\,s(z)\,\frac{\partial T(z,\mu_B)}{\partial z}.
 \label{eq:omega}
\end{equation}
At each chemical potential we integrate from a common reference horizon $z_{\rm ref}$, so the reference term cancels in differences between branches. The two outer branches with $C_{\mu_B}>0$ have equal $\Omega$ at the same $(T,\mu_B)$ on the fixed-$\mu_B$ equal-area line. This is the Maxwell equal-area construction in the $T$--$s$ plane. With $A$ and $f$ held fixed, the cross-derivative relation $(\partial s/\partial\mu_B)_T=(\partial n_B/\partial T)_{\mu_B}$ need not hold. We test it in Sec.~\ref{sec:results_cep}.
For $\mu_B<\mu_{B,*}$, we define the pseudocritical temperature $T_{\rm pc}(\mu_B)$ by the minimum of $s/C_{\mu_B}$ at fixed $\mu_B$. This ratio reduces to $c_s^2$ at $\mu_B=0$ and vanishes at the CEP, where the crossover line joins the equal-area line.


\section{Data and reconstruction procedure}\label{sec:training}
\subsection{Lattice inputs}
The inputs are summarized in Table~\ref{tab:inputs}.
The $N_f=0$ reconstruction uses only zero-density entropy data on the deconfined branch~\cite{Borsanyi:2012ve}; it tests the geometric sector and has no baryon sector.
The dynamical reconstructions use entropy data for $N_f=2$~\cite{Burger:2014xga} and $N_f=2+1+1$~\cite{Borsanyi:2025dyp}, together with the corresponding baryon susceptibilities~\cite{Datta:2016ukp,Borsanyi:2018grb}.

\begin{table*}[t]
\centering\small
\setlength{\tabcolsep}{4pt}
\caption{Reconstruction inputs and calibration intervals.
WB denotes the Wuppertal--Budapest collaboration. Both four-flavor fits use the same source lattice tables. Section~\ref{sec:hrg} describes how adding the HRG targets changes the effective weights of the shared density-increment data. For the HRG-constrained fit, Thermal-FIST curves down to $T=80$~MeV are smoothly matched over $120$--$135$~MeV ($s/T^3$), $135$--$150$~MeV ($\chi_2^B$), and approximately $140$--$155$~MeV ($\Delta_B$).}
\label{tab:inputs}
\begin{tabular}{@{}p{0.13\textwidth}p{0.33\textwidth}p{0.33\textwidth}p{0.15\textwidth}@{}}
\toprule
\RR Setup & \RR Entropy input & \RR Susceptibility input & \RR Low-$T$ continuation\tabularnewline
\midrule
\RR $N_f=0$
  & \RR Deconfined pure gauge, $270$--$795$~MeV~\cite{Borsanyi:2012ve}
  & \RR None
  & \RR None\tabularnewline[3pt]
\RR $N_f=2$
  & \RR Twisted-mass Wilson, $N_\tau\leq12$, $190$--$424$~MeV~\cite{Burger:2014xga}
  & \RR Staggered, $N_\tau=8$, $m_\pi/m_\rho\simeq0.4$, $190$--$424$~MeV~\cite{Datta:2016ukp}
  & \RR None\tabularnewline[3pt]
\RR $N_f=2+1+1$
  & \RR Physical-mass stout-staggered, continuum extrapolated, $120$--$295$~MeV~\cite{Borsanyi:2025dyp}
  & \RR Physical-mass WB, $N_\tau=12$, $135$--$220$~MeV~\cite{Borsanyi:2018grb}
  & \RR None\tabularnewline[3pt]
\RR $N_f=2+1+1$, HRG
  & \RR Same as lattice-only fit
  & \RR Same as lattice-only fit
  & \RR HRG with smooth matching\tabularnewline
\bottomrule
\end{tabular}
\end{table*}

We derive the two-flavor entropy input from the equation of state for the twisted-mass Wilson ensemble with $m_\pi\simeq360$~MeV (Fig.~12(a) of Ref.~\cite{Burger:2014xga}). The susceptibility input comes from staggered-fermion simulations at different quark masses~\cite{Datta:2016ukp}.
The $(2+1+1)$-flavor inputs are at physical quark masses, and the susceptibility data are at finite lattice spacing.
Each reconstruction is therefore an effective description of its input data set, and differences between the reconstructions combine the effects of flavor content, quark masses, and discretization.

For the dynamical systems, a supplementary target is obtained from the Taylor expansion of the pressure at fixed temperature,
\begin{equation}
 \frac{n_B}{T^3}=\chi_2^B x+\frac{\chi_4^B}{3!}x^3
 +\frac{\chi_6^B}{5!}x^5+\cdots,
 \qquad x=\frac{\mu_B}{T}.
 \label{eq:taylor}
\end{equation}
The baryon susceptibilities are $\chi_n^B(T)=\left.\partial^n(p/T^4)/\partial x^n\right|_{T,\,x=0}$. At $x=1$, truncating the pressure at fourth order gives $n_B/T^3\simeq\chi_2^B+\chi_4^B/6$. We assign this lattice-derived density target a nominal $10\%$ width, which sets the increment uncertainty $\sigma_{\Delta_B}=\sqrt{(\sigma_{\chi_4^B}/6)^2+[0.10(\chi_2^B+\chi_4^B/6)]^2}$ used in the loss below.
To avoid counting the leading susceptibility contribution twice, the loss uses the density increment
\begin{equation}
 \Delta_B(T)\equiv\left.\frac{n_B}{T^3}\right|_{x=1}-\chi_2^B(T),
 \label{eq:densityincrement}
\end{equation}
whose Taylor-derived target is $\chi_4^B/6$. In the $(2+1+1)$-flavor lattice data~\cite{Borsanyi:2018grb}, the sixth-order term $|\chi_6^B|/120$ at $x=1$ remains below $10\%$ of $\chi_4^B/6$ (and below $0.8\%$ of the total density) throughout $135$--$220$~MeV.

\subsection{Parametrization and optimization}
Let $\boldsymbol{\theta}_A$ denote the weights and biases of the warp-factor network. For each flavor sector we write
\begin{equation}
 A(z;\boldsymbol{\theta}_A)=-\frac{z}{z_0}\,\sigma\!\left[\mathcal{N}_A(z/z_0;\boldsymbol{\theta}_A)\right],\; z_0=1\,\mathrm{GeV}^{-1},
 \label{eq:networkA}
\end{equation}
where $\mathcal{N}_A$ is a fully connected network with dimensionless input $z/z_0$, four hidden layers of $64$ neurons each, and $\tanh$ activations. The sigmoid $\sigma(y)=(1+e^{-y})^{-1}$ enforces $A(0)=0$ and $-z/z_0<A(z)<0$ for $z>0$. The linear UV behavior $A(z)\sim -c_1 z$ ($c_1>0$) preserves asymptotic $\mathrm{AdS}_5$ geometry and gives $\phi^{\prime\,2}(z)\sim 12c_1/z>0$ with $\phi(0)=0$. This corresponds to a relevant scalar operator of dimension $\Delta=7/2$ whose dual bulk mass satisfies the Breitenlohner--Freedman bound.
The gauge profile has its own parameter vector $\boldsymbol{\theta}_f$. For $N_f=2+1+1$, $f(z;\boldsymbol{\theta}_f)=\exp[\mathcal{N}_f(z/z_0;\boldsymbol{\theta}_f)]$, where $\mathcal{N}_f$ has the same hidden-layer architecture. For $N_f=2$, we use $\ln f(z;\boldsymbol{\theta}_f)=S[\ln(z/z_0);\boldsymbol{\theta}_f]$. The cubic B-spline $S$ has 56 trainable, non-increasing coefficients on a uniform logarithmic grid over $z\in[10^{-4},20]~\mathrm{GeV}^{-1}$. Below the smallest knot, the spline takes its boundary value so that $f(0)$ and $I_2(z)$ remain finite.
The spline enforces $f>0$ and $\mathrm{d} f/\mathrm{d} z\leq0$ and suppresses oscillations in the infrared region that is only weakly constrained by the two-flavor data.
The geometric architecture is thus common to all systems, whereas the gauge-sector representation is adapted to the available data.

\begin{figure}[tbp]
\centering
\includegraphics[width=\columnwidth]{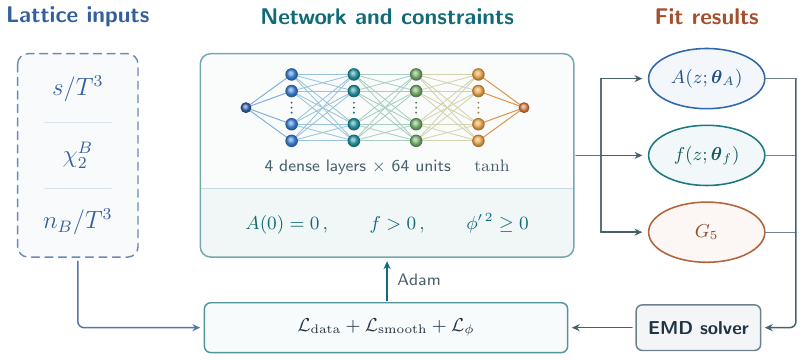}
\caption{Training scheme for the holographic reconstruction. The lattice inputs constrain the profiles $A(z;\boldsymbol{\theta}_A)$ and $f(z;\boldsymbol{\theta}_f)$ and the Newton constant $G_5$ (denoted $G$ in AdS units). At each step the EMD solver evaluates the observables. Adam updates the fit parameters using the data loss $\mathcal L_{\rm data}$ and the penalties $\mathcal L_{\rm smooth}$ for rough profiles and $\mathcal L_\phi$ for negative $\phi^{\prime\,2}$. The density input at $\mu_B/T=1$ enters through the increment $\Delta_B$ in Eq.~\eqref{eq:densityincrement}.
For $N_f=2$, $f(z)$ is instead parametrized by a monotonic cubic B-spline.}
\label{fig:workflow}
\end{figure}

\begin{figure}[tbp]
\centering
\includegraphics[width=0.85\columnwidth]{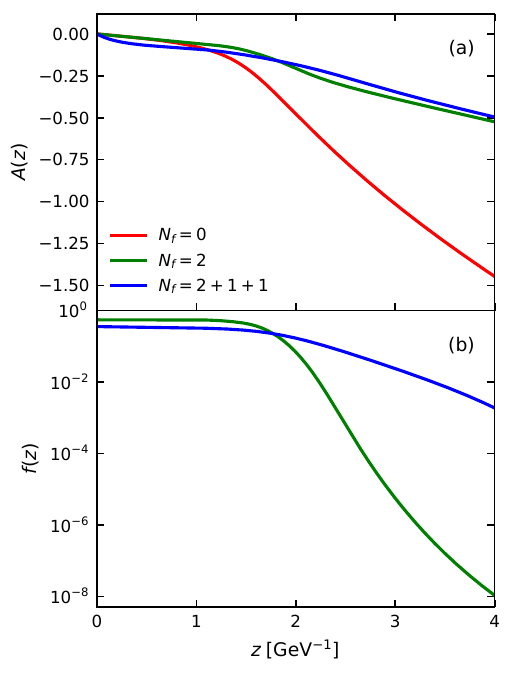}
\caption{Reconstructed warp factor $A(z)$ (a) and gauge kinetic function $f(z)$ on a logarithmic scale (b) for the lattice-only fits. The $N_f=2$ gauge function is represented by the monotonic spline and the $N_f=2+1+1$ function by a neural network.
There is no baryon sector for $N_f=0$.}
\label{fig:profiles}
\end{figure}

We fit $G$ jointly with $\boldsymbol{\theta}_A$ and, for dynamical flavors, $\boldsymbol{\theta}_f$. We suppress the parameter arguments in the background equations and thermodynamic observables.
The data loss combines uncertainty-weighted mean-squared residuals for $s/T^3$, $\chi_2^B$, and $\Delta_B$. We use diagonal weights because full covariance matrices are unavailable for the lattice inputs. The roughness penalty $\mathcal{L}_{\rm smooth}$ suppresses large radial second differences of $A$ and $\ln f$. The penalty $\mathcal{L}_\phi$ acts where $\phi^{\prime\,2}$ is negative, through $\max(0,-\phi^{\prime\,2})$ on the radial grid.
For the dynamical systems, training proceeds in two stages: $s/T^3$ and $\chi_2^B$ are fitted first, after which $\Delta_B$ is added (Fig.~\ref{fig:workflow}).
We use Adam~\cite{Kingma:2014adam} with a cosine learning-rate schedule~\cite{Loshchilov:2016sgdr} and an exponential moving average of the parameters with decay $0.999$. All fits use a logarithmic horizon grid over $z_h\in[0.02,20]~\mathrm{GeV}^{-1}$. The numbers of horizon points and radial quadrature points per horizon are $(400,200)$ for $N_f=0$ and $2$ and $(320,160)$ for $N_f=2+1+1$. The penalty weights are $(w_{\rm reg},w_\phi)=(10^{-6},10^{-3})$, $(10^{-5},10)$, and $(10^{-6},10^3)$ for $N_f=0$, $2$, and $2+1+1$, respectively. In the same order, the fits take $8000$, $6000+3000$, and $12\,000+5000$ optimization steps.

For each observable $y$ we report the root-mean-square of the normalized residuals,
\begin{equation}
 r_i=\frac{y_i^{\rm model}-y_i^{\rm data}}{\sigma_i},
 \qquad r_{\rm rms}=\sqrt{\frac{1}{N}\sum_{i=1}^{N} r_i^2},
 \label{eq:rms}
\end{equation}
where $y_i^{\rm model}$ is the prediction for target $y_i^{\rm data}$ with assigned uncertainty $\sigma_i$, and $N$ is the number of points for that observable.


\section{Results and discussion}\label{sec:results}
\begin{figure*}[tb]
\centering
\includegraphics[width=0.80\textwidth]{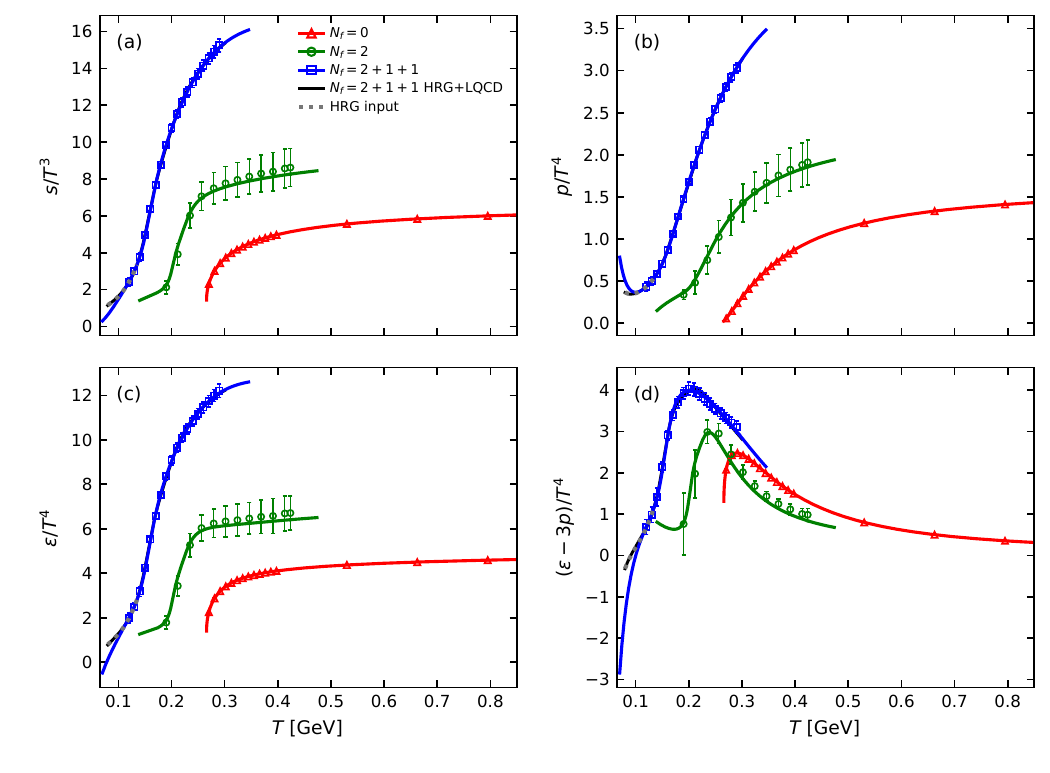}
\caption{Entropy density (a), pressure (b), energy density (c), and trace anomaly (d) at zero chemical potential. Curves show the reconstructions and symbols the lattice results.
The black curves show the HRG-constrained $(2+1+1)$-flavor reconstruction. The gray dotted curves show the matched low-temperature entropy input in panel (a) and the thermodynamic quantities derived from it in panels (b)--(d).
Curve segments outside the input intervals of Table~\ref{tab:inputs} are extrapolations.}
\label{fig:eos}
\end{figure*}

\subsection{Learned warp factor and gauge coupling}
Figure~\ref{fig:profiles} shows the reconstructed bulk functions.
The three warp factors nearly coincide close to the boundary, but at larger $z$ the $N_f=0$ profile decreases much more rapidly than those of the dynamical systems, which remain close to each other.
The two-flavor gauge profile in Fig.~\ref{fig:profiles}(b) is nearly constant up to $z\approx1.5~\mathrm{GeV}^{-1}$ and falls by nearly eight orders of magnitude between there and $z=4~\mathrm{GeV}^{-1}$. The $(2+1+1)$-flavor profile falls more gradually. Within the two-flavor susceptibility interval ($T=190$--$424$~MeV), $f(z_h)$ falls by a factor of about 30 as $z_h$ increases from $0.77$ to $2.17~\mathrm{GeV}^{-1}$. The corresponding decrease in the four-flavor fit is about a factor of 14 over $z_h=1.55$--$3.10~\mathrm{GeV}^{-1}$. Equation~\eqref{eq:chi2} relates the susceptibility to the radial integral of the inverse gauge function through $T^2\chi_2^B=[16\pi G I_2(z_h)]^{-1}$. Beyond $z\simeq2.17~\mathrm{GeV}^{-1}$, the two-flavor profile falls by more than six further orders of magnitude. In this region outside the data interval, the monotonic spline and its roughness penalty govern the infrared extrapolation of $\ln f$.

Gauge profiles compatible with the same zero-density EoS can yield different finite-density continuations~\cite{Chen:2026cio}, making the baryon-sector calibration of Sec.~\ref{sec:baryon} essential for the CEP.

\subsection{Equation of state at zero chemical potential}\label{sec:eos}
The entropy density and the derived thermodynamic observables are shown in Fig.~\ref{fig:eos}.
The rms entropy residuals, in units of the assigned uncertainties, are $0.34$, $0.33$, $0.31$, and $0.25$ for the $N_f=0$, two-flavor, lattice-only $(2+1+1)$-flavor, and HRG-constrained fits, respectively.
The corresponding normalizations are $G=1.155$, $0.7638$, $0.3466$, and $0.3712$. For the three dynamical fits with a baryon sector, the corresponding fitted ultraviolet gauge normalizations are $f(0)=0.5489$ ($N_f=2$), $0.3551$ ($N_f=2+1+1$), and $0.3618$ ($N_f=2+1+1$, HRG).
In the conformal limit $z_h\to0$ ($T\to\infty$), the model gives $s/T^3\to\pi^3/(4G)$. The smaller fitted $G$ at higher flavor number corresponds to a larger asymptotic value of the scaled entropy. The fits determine this effective normalization over the calibration intervals.

We fix the integration constants in Eq.~\eqref{eq:pressure} using one reference pressure per flavor system. For $N_f=0$ we take $p/T^4=0.0571$ at $270.3$~MeV~\cite{Borsanyi:2012ve}. For $N_f=2$ we use the HRG-based estimate of $0.302$ at $174$~MeV~\cite{Burger:2014xga}. For $N_f=2+1+1$ we use $0.433$ at $120$~MeV~\cite{Borsanyi:2025dyp}, the common reference for the two $(2+1+1)$-flavor fits.
These constants fix the normalization of $p$, $\epsilon$, and $\epsilon-3p$, whereas the speed of sound requires only the entropy and its derivative.

\begin{figure}[tbp]
\centering
\includegraphics[width=0.88\columnwidth]{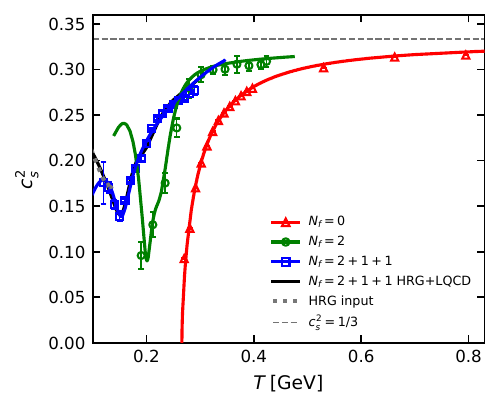}
\caption{Squared speed of sound at $\mu_B=0$ calculated from the fitted entropy.
Symbols show lattice results; the line styles follow Fig.~\ref{fig:eos}, with the black curve denoting the HRG-constrained result. The dashed horizontal line marks the conformal value $c_s^2=1/3$. Curve segments outside the entropy intervals of Table~\ref{tab:inputs} (such as $N_f=2$ below $0.19$~GeV) are extrapolations.}
\label{fig:sound}
\end{figure}

Figure~\ref{fig:sound} shows the squared speed of sound. For the dynamical systems, $c_s^2$ develops a minimum in the transition region and approaches the conformal value $1/3$ from below at higher temperatures.
The $(2+1+1)$-flavor minimum lies near $T\approx0.15$~GeV, close to the pseudocritical temperature of physical-mass QCD~\cite{HotQCD:2018pds}. The two-flavor minimum is deeper and occurs near $0.2$~GeV, consistent with the heavier pion mass of the two-flavor entropy ensemble. Comparison with lattice $c_s^2$ tests the local entropy slope more directly than the comparisons of pressure and energy density.

For $N_f=0$, the fit covers only the deconfined branch.
Just below the lowest fitted temperature, $T_0(z_h)$ has a minimum and the squared speed of sound vanishes.
This minimum marks the lower spinodal endpoint of the stable deconfined branch, consistent with the first-order nature of the SU(3) transition. Pure SU(3) thermodynamics, including derivative-sensitive quantities such as the speed of sound and the specific heat, has also been studied in holographic~\cite{Chen:2020ath,Chen:2024ckb,Chen:2025kqb} and lattice-data-driven~\cite{Shen:2026wvb} frameworks.

Below the fitted interval, the lattice-only continuation is less constrained, and the pressure, energy density, and trace anomaly depend on how the entropy is continued and on the pressure anchor.
In the lattice-only $(2+1+1)$-flavor fit, integrating the extrapolated low-$T$ entropy downward from the $120$~MeV pressure anchor leaves a small positive residual pressure as $T\to0$. Below about $0.1$~GeV, $p/T^4$ therefore turns upward as the temperature falls, while $\epsilon/T^4$ and $(\epsilon-3p)/T^4$ turn downward (Fig.~\ref{fig:eos}). The energy density $\epsilon=Ts-p$ eventually becomes negative below $\sim0.09$~GeV. The HRG constraint gives a smooth, hadron-gas-like continuation toward low $T$ (Sec.~\ref{sec:hrg}).

\subsection{Baryon response}\label{sec:baryon}
\begin{figure}[tbp]
\centering
\includegraphics[width=\columnwidth]{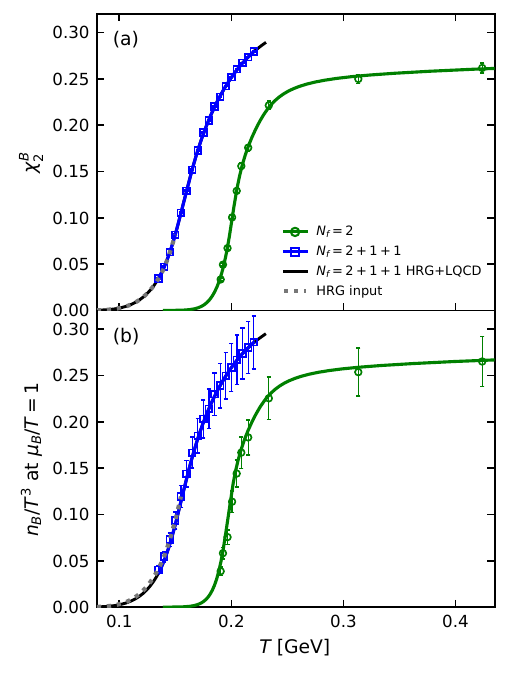}
\caption{Second-order baryon susceptibility at zero density (a) and baryon density at $\mu_B/T=1$ (b).
Curves show the reconstructions and symbols the lattice (a) and Taylor-derived (b) targets; the black curve is the HRG-constrained $(2+1+1)$-flavor result.
The density target is constructed from the fourth-order Taylor expansion of the pressure, Eq.~\eqref{eq:taylor}.}
\label{fig:baryon}
\end{figure}

Figure~\ref{fig:baryon} compares the reconstructed second-order susceptibility at zero density and the baryon density at $x=1$ with their respective targets.
For the two-flavor, lattice-only $(2+1+1)$-flavor, and HRG-constrained fits, the rms residuals are $1.08$, $1.10$, and $0.96$ for $\chi_2^B$, and $1.01$, $0.37$, and $0.38$ for $\Delta_B$.
The fitted gauge profiles thus reproduce the baryon-sector targets at the level of their assigned widths.

In both dynamical systems, $\chi_4^B$ enters the loss only through the Taylor-derived target of $\Delta_B$; the model's $\chi_4^B$ is not fitted as a separate observable.
The nonlinear EMD dynamics generate the model density at $x=1$, including contributions from all orders in Eq.~\eqref{eq:taylor}. The nonlinear terms enter the fit through their sum in $\Delta_B$. At $x=1$, the linear $\chi_2^B$ term dominates the total density. The $10\%$ tolerance in $\sigma_{\Delta_B}$ applies to that total. Agreement in Fig.~\ref{fig:baryon}(b) therefore leaves the fourth-order response loosely constrained. For the central lattice-only $(2+1+1)$-flavor fit, the model $\Delta_B$ at $T=145$~MeV lies $48\%$ below its target yet deviates by only $0.66$ training widths. Although $r_{\rm rms}=0.37$ for $\Delta_B$, the fourth-order response obtained directly by differentiating the model baryon density has a normalized rms residual of $5.43$ against lattice $\chi_4^B$.

In paired stage-two refits, we hold the stage-one checkpoint and loss normalization fixed. Halving the lattice density tolerance from $10\%$ to $5\%$ lowers $\mu_{B,*}$ by $51$--$60$~MeV across three seeds. For the baseline fit used in this comparison, $\mu_{B,*}$ falls from $871.7$ to $813.6$~MeV, while the entropy residual rises from $0.31$ to $0.45$. This endpoint displacement is comparable to the HRG shift below. Omitting $\Delta_B$ by evaluating the stage-one fits alone preserves the endpoint ordering, and the $(2+1+1)$-flavor replica interval remains narrower with HRG. The median values of $\mu_{B,*}$ are $519$~MeV for $N_f=2$ (across fixed-data seeds), $873\,[798,944]$~MeV for lattice-only $N_f=2+1+1$, and $964\,[936,979]$~MeV with HRG.

\subsection{Finite-density phase structure and critical endpoint}\label{sec:results_cep}
\begin{figure}[tbp]
\centering
\includegraphics[width=\columnwidth]{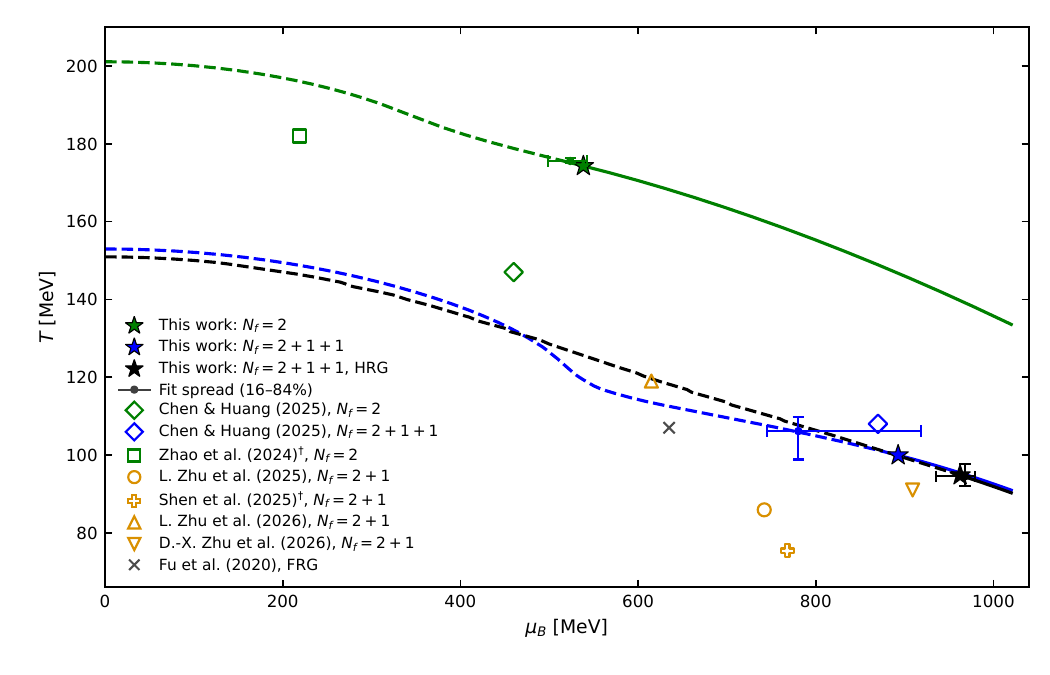}
\caption{Phase diagrams for $N_f=2$ (green) and $N_f=2+1+1$ without (blue) and with (black) the HRG constraint. Dashed curves trace the minimum of $s/C_{\mu_B}$ and solid curves the fixed-$\mu_B$ equal-area line from Eq.~\eqref{eq:omega}. Stars mark the central fits in Table~\ref{tab:endpoints}. Filled circles mark the median endpoint coordinates of the accepted replicas (6 of 10 two-flavor fits and 9 of 10 four-flavor pairs). Horizontal bars span the 16th--84th percentiles in $\mu_{B,*}$, and vertical bars span the corresponding percentiles in $T_*$. Open symbols denote holographic estimates~\cite{Chen:2024mmd,Zhao:2023gur,Zhu:2025gxo,Shen:2025zkj,Zhu:2026vve,Zhu:2026dmc}, with daggers identifying fixed-action EMD calculations. The cross denotes the functional renormalization group result~\cite{Fu:2019hdw}.}
\label{fig:endpoints}
\end{figure}

Figure~\ref{fig:endpoints} shows the crossover and fixed-$\mu_B$ equal-area lines obtained from Eq.~\eqref{eq:temperature} using the criteria of Sec.~\ref{sec:cep}. The two-flavor branches merge at higher $T_*$ and lower $\mu_{B,*}$ than in either four-flavor fit (Table~\ref{tab:endpoints}).

We generate ten replicas per flavor system by varying the initialization and sampling the lattice inputs with diagonal Gaussian errors. We construct the density target from each susceptibility draw. The four-flavor fits with and without HRG share the draw and initialization within each pair. All ten two-flavor fits yield a positive-temperature cusp. We reject four solely because $\phi^{\prime\,2}$ becomes negative somewhere between the AdS boundary and the cusp horizon ($0<z\leq z_h^*$). Nine four-flavor pairs pass both the cusp and reality checks. In the remaining pair only the lattice-only fit fails the reality check. Table~\ref{tab:endpoints} gives the medians and intervals conditional on acceptance. These intervals quantify fit variability and exclude the uncertainty of the high-density continuation.

\begin{table*}[t]
\centering\small
\setlength{\tabcolsep}{6pt}
\caption{Central branch-merger cusps [Eq.~\eqref{eq:cusp}] and medians of the accepted replicas. Brackets give marginal 16th--84th percentiles. Central $\mu_{B,*}/T_*$ values use unrounded coordinates.}
\label{tab:endpoints}
\begin{tabular}{@{}lrrrrrr@{}}
\toprule
 & \multicolumn{4}{c}{Central fit} & \multicolumn{2}{c}{Accepted replicas}\\
\cmidrule(lr){2-5}\cmidrule(l){6-7}
Fit & $T_*$ [MeV] & $\mu_{B,*}$ [MeV] & $\mu_{B,*}/T_*$ & $z_h^*$ [$\mathrm{GeV}^{-1}$] & $T_*$ [MeV] & $\mu_{B,*}$ [MeV]\\
\midrule
$N_f=2$ & 174.3 & 538.4 & 3.09 & 2.17 & $175.6\,[175.0,176.2]$ & $524\,[499,543]$\\
$N_f=2+1+1$ & 99.9 & 892.7 & 8.93 & 3.39 & $106\,[99,110]$ & $780\,[745,918]$\\
$N_f=2+1+1$, HRG & 94.8 & 962.5 & 10.15 & 3.23 & $95\,[92,98]$ & $968\,[936,979]$\\
\bottomrule
\end{tabular}
\end{table*}

Fitting $T_{\rm pc}(\mu_B)=T_{\rm pc}(0)\,[1-\kappa_2(\mu_B/T_{\rm pc}(0))^2+\mathcal{O}(\mu_B^4)]$ up to $\mu_B=300$~MeV gives $(T_{\rm pc}(0),\kappa_2)\simeq(153~\mathrm{MeV},0.013)$ for the lattice-only four-flavor fit and $(151~\mathrm{MeV},0.014)$ with HRG. The sound-speed minima are about 4 and 6~MeV below the lattice chiral crossover temperature of $156.5(1.5)$~MeV~\cite{HotQCD:2018pds}. The curvatures agree with the lattice estimates $0.012(4)$~\cite{HotQCD:2018pds} and $0.0153(18)$~\cite{Ding:2024sux,Borsanyi:2020fev}. The lattice curvatures for $\mu_S=\mu_Q=0$, as in our model, and for strangeness-neutral matter agree within uncertainties. The two-flavor fit gives $T_{\rm pc}(0)\simeq201$~MeV, consistent with its heavier pions.

The crossover line was not used in the fit, so its curvature tests the continuation to small $\mu_B$. The density input reaches only $\mu_B/T=1$, while the cusps occur at $\mu_{B,*}/T_*\simeq3$ for two flavors and $9$--$10$ for four. Their locations therefore depend on the EMD continuation to high density. The physical-mass four-flavor estimates lie above the region $\mu_B<450$~MeV excluded at $2\sigma$ for strangeness-neutral QCD~\cite{Borsanyi:2025dyp}.

At fixed $A(z)$, the infrared gauge profile $f(z)$ enters the cusp condition through $C(z_h)$. For the two-flavor cusp at $T_*=174.3$~MeV, $z_h^*=2.17~\mathrm{GeV}^{-1}$ lies at the low-temperature edge of the zero-density lattice range ($T_0\simeq190$~MeV), where $f(z)$ falls steeply [Fig.~\ref{fig:profiles}(b)]. For four flavors, the lattice-only cusp at $z_h^*=3.39~\mathrm{GeV}^{-1}$ ($T_0\simeq126$~MeV) lies within the entropy range, which reaches $3.59~\mathrm{GeV}^{-1}$. It samples $f(z)$ beyond the susceptibility data, which end at $3.10~\mathrm{GeV}^{-1}$. The HRG inputs extend to $5.51~\mathrm{GeV}^{-1}$, covering the cusp at $3.23~\mathrm{GeV}^{-1}$ ($T_0\simeq131$~MeV).

All three central backgrounds satisfy $\phi^{\prime\,2}\geq0$ up to their cusps and along the displayed equal-area branches. The largest horizons are $3.14$, $5.02$, and $4.23~\mathrm{GeV}^{-1}$ for two flavors and for four flavors without and with HRG, respectively. On the two-flavor branches the minimum of $\phi^{\prime\,2}$ is about $0.022~\mathrm{GeV}^2$ using every fourth tabulated point for cubic interpolation and $0.017~\mathrm{GeV}^2$ using every eighth point or second-order finite differences. All three prescriptions preserve positivity to $z=20~\mathrm{GeV}^{-1}$, although direct interpolation of every single-precision knot gives local sign flips in $A^{\prime\prime}$.

Refitting the lattice-only four-flavor data with the two-flavor monotonic B-spline preserves the endpoint ordering. We keep the data, warm start, and optimization schedule fixed and refine the $\phi^{\prime\,2}$ penalty grid from 200 uniform points to 540 points with finer spacing at $z\leq6~\mathrm{GeV}^{-1}$. The fit gives $r_{\rm rms}=(0.73,0.77,0.37)$ for $(s/T^3,\chi_2^B,\Delta_B)$ and $\phi^{\prime\,2}>0$. The cusp moves to $(T_*,\mu_{B,*})=(102.4,863.6)$~MeV, a shift of $(+2.5,-29.1)$~MeV, within the replica spread.

The holographic estimates in Fig.~\ref{fig:endpoints} place the two-flavor cusps at higher temperatures and lower chemical potentials~\cite{Zhao:2023gur,Chen:2024mmd} than the $(2+1)$- and $(2+1+1)$-flavor cusps~\cite{Chen:2024mmd,Zhu:2025gxo,Shen:2025zkj,Zhu:2026vve,Zhu:2026dmc}. Our lattice-only four-flavor cusp is close to the analytic EMD estimate $(108,870)$~MeV~\cite{Chen:2024mmd}. The functional renormalization group gives a similar temperature at a lower chemical potential, $(107,635)$~MeV~\cite{Fu:2019hdw} (see also Refs.~\cite{Gao:2020qsj,Gao:2020fbl,Fu:2023lcm,Gunkel:2021oya}). The HRG fit is close to the earlier $(2+1)$-flavor NNHM result obtained with HRG~\cite{Zhu:2026dmc}. Differences in lattice inputs and parametrizations preclude isolating the charm contribution in this comparison~\cite{Chen:2024mmd,Jokela:2026jkh}.

Up to $\mu_B=1.02$~GeV, the fixed-$\mu_B$ equal-area slopes differ from the equilibrium Clausius--Clapeyron value $\mathrm{d}T/\mathrm{d}\mu_B=-\Delta n_B/\Delta s$ by $45\%$--$62\%$ for two flavors, $34\%$--$39\%$ for the lattice-only four-flavor fit, and $31\%$--$32\%$ with HRG. Imposing Maxwell integrability, $(\partial s/\partial\mu_B)_T=(\partial n_B/\partial T)_{\mu_B}$, fixes the shape of the gauge profile,
\begin{equation}
 f_{\rm cl}(z)=\frac{4f(0)e^{5A(z)}I_1(z)}{z^4\left[1-zA'(z)\right]},
 \label{eq:closuref}
\end{equation}
leaving $A(z)$, $G$, and $f(0)$ to fit $s/T^3$ and $\chi_2^B$ at $\mu_B=0$. With $\Delta_B$ omitted, the entropy $r_{\rm rms}$ rises from $0.33$ to $1.18$ for two flavors, from $0.31$ to $4.67$ for the lattice-only four-flavor fit, and from $0.25$ to $5.59$ with HRG. None of the three refits yields an admissible cusp for $0.6\leq z_h\leq5.5~\mathrm{GeV}^{-1}$, $30<T<300$~MeV, and $\mu_B<2$~GeV. We therefore interpret the cusps as branch mergers of the fixed-profile backgrounds and the equal-area lines as estimates of coexistence.

\subsection{Effect of the low-temperature HRG constraint}\label{sec:hrg}
We finally examine a controlled low-temperature modification of the $(2+1+1)$-flavor reconstruction.
HRG models describe lattice thermodynamics and conserved-charge fluctuations well at low temperatures~\cite{Karsch:2003vd,Karsch:2003zq,Tawfik:2004sw,Huovinen:2009yb,HotQCD:2012fhj,Vovchenko:2014pka}. Extensions that include interactions have also been tested against lattice results~\cite{Andronic:2012ut,Albright:2014gva,Vovchenko:2016rkn,Huovinen:2017ogf}. Reference~\cite{Lysenko:2026ctu} models the change from hadronic to partonic degrees of freedom across the crossover.
We generate HRG curves down to $T=80$~MeV with Thermal-FIST~\cite{Vovchenko:2019pjl}. Before matching, we multiply the HRG values of $s/T^3$, $\chi_2^B$, and $n_B/T^3$ by 1.110, 0.978, and 1.070, respectively. We blend the rescaled inputs with the lattice or Taylor-derived targets using cubic smoothstep functions and assign a $5\%$ model tolerance to the HRG and blended points.
The matching windows are $120$--$135$~MeV for the entropy, $135$--$150$~MeV for $\chi_2^B$, and approximately $140$--$155$~MeV for $\Delta_B$. The finite-density HRG table imposes $n_S=0$ ($\mu_Q=\mu_C=0$), whereas the lattice comparison for our single-U(1) model uses $\mu_S=0$. In a paired check, using an HRG table at $\mu_S=0$ moves the matched cusp from $(94.7,964.9)$ to $(95.1,957.6)$~MeV.
The lattice-only and HRG-constrained fits share their initialization checkpoint, parametrization, grids, regularization, optimization schedule, and pressure anchor. Adding the low-temperature HRG targets changes the point count and the stage-two loss normalization. In the nominal HRG fit, each shared lattice $\Delta_B$ point receives about $1/8000$ of its effective weight in the lattice-only fit. The nominal endpoint shift thus includes the effects of both the low-temperature input and the fitting protocol.

The nominal HRG protocol shifts the central endpoint by $(\Delta T_*,\Delta\mu_{B,*})=(-5.2,+69.8)$~MeV (Table~\ref{tab:endpoints}). It regularizes the low-temperature continuation of the lattice-only equation of state discussed in Sec.~\ref{sec:eos} while leaving the higher-temperature observables nearly unchanged (Figs.~\ref{fig:eos} and \ref{fig:baryon}).
The HRG fit raises $\mu_{B,*}$ in eight of the nine admissible replica pairs. The same count holds when the shared lattice $\Delta_B$ points receive equal per-point weights in stage two. The marginal 16th--84th percentile width decreases from $173$~MeV in the lattice-only fit to $43$~MeV with the nominal HRG weights and $44$~MeV with equalized weights. With a $10\%$ HRG tolerance, the same paired protocol gives an admissible cusp at $(T_*,\mu_{B,*})=(95.1,953.8)$~MeV, a shift of $(\Delta T_*,\Delta\mu_{B,*})=(-4.9,+61.1)$~MeV relative to the lattice-only central fit. At $2.5\%$ tolerance, the fitted background violates $\phi^{\prime\,2}\geq0$.


\section{Conclusions}\label{sec:conclusions}
We have extended the neural-network holographic model to $N_f=0$, $N_f=2$, and $N_f=2+1+1$.
Lattice entropy data constrain the warp factor $A(z)$ and the normalization $G$, while baryon susceptibilities and a Taylor-derived density increment constrain the gauge kinetic function $f(z)$.
The reconstructed backgrounds describe the fitted observables within their assigned uncertainties. Within the calibration intervals, the pressure, energy density, trace anomaly, and speed of sound derived from the zero-density entropy agree with lattice QCD. The $(2+1+1)$-flavor crossover curvature $\kappa_2\simeq0.013$ also agrees with lattice QCD, although the crossover line was not used in the fit.

At finite $\mu_B$, the two-flavor reconstruction gives a higher endpoint temperature and a lower endpoint chemical potential than the $(2+1+1)$-flavor reconstruction (Table~\ref{tab:endpoints}). This ordering persists when both fits use the same monotonic spline for $f(z)$. The $5\%$ HRG matching protocol regularizes the low-temperature EoS with little change in the low-density crossover temperature or curvature. The upward shift in $\mu_{B,*}$ and its smaller spread across replicas persist when the shared lattice $\Delta_B$ points receive equal weights in the two fits. The endpoint coordinates also depend on the tolerance assigned to $\Delta_B$.

A Bayesian analysis of the learned functions~\cite{Hippert:2023bel,Zhu:2025gxo,Zhu:2026vve,Chen:2025fpd,Zhu:2025xiz} could give credible regions for the model endpoint. Critical exponents could be extracted with the methods of Refs.~\cite{Chen:2018vty,Sun:2025uga,Xiao:2026dzb}. The flavor-dependent profiles also provide effective backgrounds for calculations of heavy-quark, transport, and spectroscopic observables at zero and at fixed nonzero $\mu_B$~\cite{Guo:2024qiq,Chen:2024epd,Chen:2026dlv}. Two results limit the equilibrium interpretation of the high-density branch mergers and equal-area lines. The fixed-$\mu_B$ slopes differ from the Clausius--Clapeyron values by $31\%$--$62\%$. Enforcing thermodynamic closure worsens the four-flavor entropy fits, and none of the three closed fits yields an admissible cusp in the searched domain.

\begin{acknowledgments}
We would like to thank Xun Chen, Li-Qiang Zhu, and Yan-Qing Zhao for helpful discussions.
The authors acknowledge the use of an AI-assisted language tool to improve the clarity and grammar of the manuscript.
This work is supported in part by the National Key Research and Development Program of China under Contract No.~2022YFA1604900 and by the National Natural Science Foundation of China (NSFC) under Grants No.~12435009, No.~12275104, and No.~12075098.
\end{acknowledgments}

\section*{Data availability}
The analysis code, configuration files, trained checkpoints, and scripts used to generate the figures and tables are publicly available at \href{https://github.com/De-Xing-Zhu/EMD-neural-network-for-Nf-0-2-2-1-1}{GitHub}.

\bibliography{ref}
\end{document}